# Observation of gap-closing-free topological phase transitions in asymmetric lattices

Huahui Qiu,[1, *] and Chunyin Qiu[2, †]

[1]School of Physics and Materials Science & Jiangxi Provincial Key Laboratory of Photodetectors, Nanchang University, Nanchang 330031, China

[2]Key Laboratory of Artificial Micro- and Nano-Structures of Ministry of Education and School of Physics and Technology, Wuhan University, Wuhan 430072, China

[*]Contact author: hhqiu@ncu.edu.cn

[†]Contact author: cyqiu@whu.edu.cn

Symmetry protection underpins conventional topological classification, and phase transitions are widely believed to require spectral gap closure. In stark contrast, a recently proposed complex-wavevector framework—built upon a generalized winding number (GWN)—supports symmetry-unprotected topological edge states and enables gap-closing-free topological phase transitions. Here, using a one-dimensional asymmetric acoustic lattice, we report the first experimental observation of such transitions without gap closure. They connect distinct gapped phases with GWNs of 0, 1, and 2, which elude Berry–Zak classification and host topological edge states whose number matches the corresponding GWN. Using reciprocal-space spectroscopy and real-space imaging, we identify the GWN-governed phases and symmetry-unprotected edge states. Crucially, through wavefunction measurements, we visualize the eigenvector geometry on the Riemann sphere and directly observe the phase transitions via changes in their enclosure relations. Our results experimentally establish a novel topological transition mechanism beyond the traditional paradigm: one that proceeds in asymmetric lattices without any spectral gap closure.

Topological insulators (TIs) have reshaped the understanding of band theory by establishing the celebrated bulk–boundary correspondence[1-10], wherein a nontrivial bulk topological invariant guarantees the emergence of robust boundary states. Most canonical topological phases are symmetry-protected: their topological classification and associated boundary modes are well-defined only within a specified set of symmetries, as systematically categorized by the Altland–Zirnbauer tenfold scheme[10-21]. Paradigmatic examples include the quantum spin Hall phase protected by time-reversal symmetry[2,3,22-24] and the Su–Schrieffer–Heeger (SSH) chain protected by chiral symmetry[25-27]. Topological crystalline insulators extend this picture by incorporating spatial symmetries such as reflection and rotation[11,13,15,28,29]. A central corollary of this framework governs topological phase transitions, which connect inequivalent gapped topological phases within a given symmetry class. Adiabatic deformations generically preserve the bulk topological invariant, requiring that a change in this invariant be accompanied by spectral gap closure, whereupon topological boundary modes emerge or vanish to demarcate distinct bulk topological phases (see Fig. 1a). This tenet guides the design and interpretation of first-order topological insulators across electronic, photonic, acoustic, and synthetic circuit platforms, as corroborated by extensive experimental demonstrations[8,9,14,16,30,31].

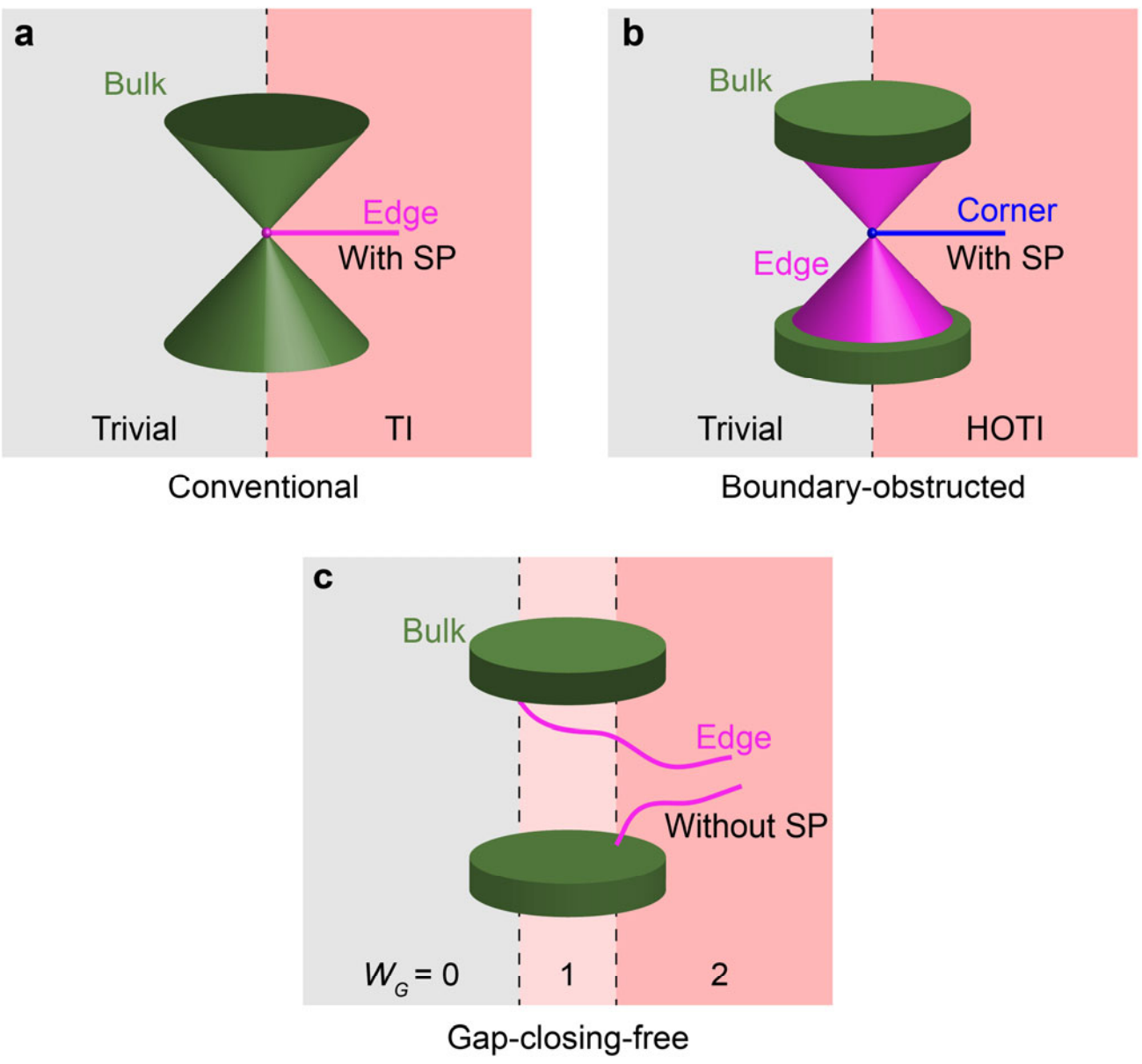

**Fig. 1 | Schematics of different topological phase transition mechanisms.** **a** Conventional first-order topological phase transition, which is driven by closing and reopening the bulk gap and gives rise to symmetry-protected edge states. **b** Boundary-obstructed higher-order topological phase transition, where the bulk gap remains open while the boundary subgap closes and reopens, producing a higher-order boundary response that is also protected by symmetry. **c** Gap-closing-free topological phase transition, where the bulk topological invariant $W_G$ changes without closing any spectral gap, generating TESs that do not require SP.

Higher-order topological insulators (HOTIs)[32-38] provide a well-known counterexample to bulk gap closing at topological transitions. Such transitions can proceed with an unbroken bulk gap, yet they do not violate the foregoing adiabatic conservation rule: the bulk topological invariant remains unchanged under parameter tuning, and topological reorganization is confined to lower-dimensional boundary subspaces[39-45]. These transitions are generically mediated by the closure and reopening of boundary subgaps, during which corner or hinge states—also with symmetry protection (SP)— restructure topologically without modifying the bulk band topology (Fig. 1b). By contrast, a topological transition that proceeds without the closure of any spectral gap—neither bulk nor boundary—and is accompanied by a change in the bulk topological invariant (Fig. 1c) has hitherto eluded experimental observation. Very recently, Zhong *et al.*[46] proposed a complex-wavevector framework that supports this new type of first-order topological transition, characterized by the generalized winding number (GWN) in the absence of SP. This transition originates from a change in the enclosure relation between bulk eigenvector degeneracy points and eigenvector-ratio loops on the Riemann sphere, which occurs when a degeneracy point crosses the loop. Nevertheless, experimentally resolving this predicted transition poses a formidable challenge. It requires reconstructing momentum-space eigenvector-ratio loops, locating bulk eigenvector degeneracy points, and assessing their topological enclosures—especially capturing the exact touching moment at the phase transition critical point.

In this Letter, we report the first experimental observation of such a topological transition without spectral gap closing. Using an acoustic platform, we implement a one-dimensional (1D) asymmetric two-band lattice model and realize three distinct gapped phases characterized by GWNs of $0$, $1$, and $2$, with the total number of topological edge states (TESs) on both boundaries matching these GWN values. Notably, these symmetry-unprotected phases with nonzero GWN would be mistakenly classified as trivial when analyzed via the conventional Berry–Zak phase. Using 3D-printed acoustic samples, we resolve these gap-closing-free phases and their transitions via momentum-space bulk spectroscopy and real-space edge-state imaging. Wavefunction measurements further reveal the Riemann-sphere representation of the eigenvector geometry, providing a direct visualization of the GWNs and the criticality governing the transitions. Our work provides compelling experimental evidence for gap-closing-free topological phase transitions, and extends the reach of topological physics to systems that lack global SP[47-50].

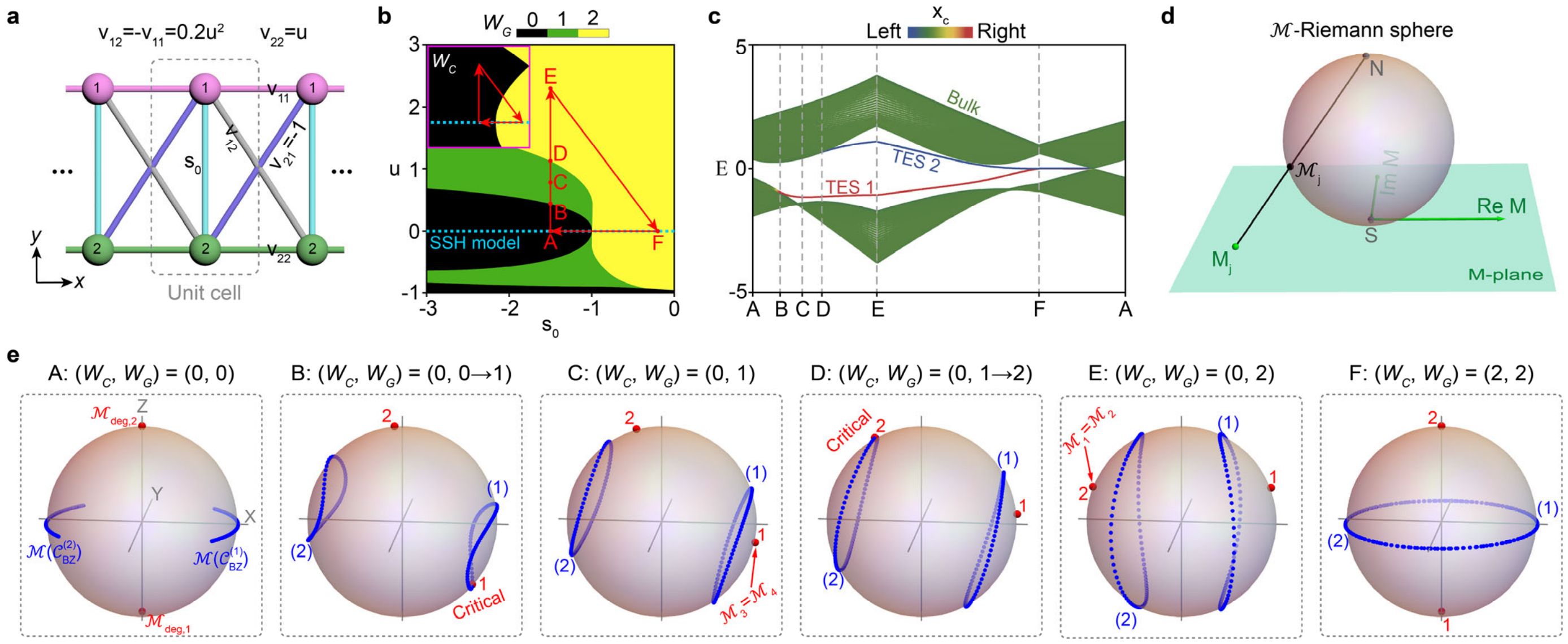

**Fig. 2 | 1D asymmetric model: topological phase diagram, edge spectra, and Riemann sphere representation.** **a** Schematic of the TB model, with the unit cell boxed by a dashed rectangle. **b** 2D phase diagram in the $(s_0, u)$ plane, shaded by the GWN $W_G$. The cyan dashed line marks the SSH limit. Inset: Conventional Berry–Zak phase $W_C$. **c** OBC spectra along the closed path in (b), with colors denoting the eigenstate center of mass ($x_c$). Notably, the bulk gap remains open at the critical points B and D. **d** Stereographic projection mapping the eigenvector-ratio $\mathrm{M}_j$ from the complex plane to $\mathcal{M}_j$ on the Riemann sphere. **e** $\mathcal{M}(\mathcal{C}_{\mathrm{BZ}})$ loops (blue dots) and bulk eigenvector degeneracy points $\mathcal{M}_{\mathrm{deg}}$ (red dots) on the Riemann sphere for the six phase points $\mathrm{A}-\mathrm{F}$, with both $W_C$ and $W_G$ labeled on each panel. At phase C (E), the pairing condition $\mathcal{M}_{\mathrm{deg},1} \equiv \mathcal{M}_3 = \mathcal{M}_4$ ($\mathcal{M}_{\mathrm{deg},2} \equiv \mathcal{M}_1 = \mathcal{M}_2$) dictates a right-localized (left-localized) edge state.

# Results

## Theoretical model

Figure 2a illustrates a 1D tight-binding (TB) model with two atoms of zero on-site energy per unit cell and five distinct real couplings: one intracell coupling $s_0$ and four intercell couplings $v_{ij}$ $(i, j = 1, 2)$. The generalized Bloch theorem[51] gives the Hamiltonian

$$H(z) = \begin{bmatrix} v_{11}(z + z^{-1}) & s_0 + v_{12}z + v_{21}z^{-1} \\ s_0 + v_{12}z^{-1} + v_{21}z & v_{22}(z + z^{-1}) \end{bmatrix}, \tag{1}$$

where $z = \mathrm{e}^{\mathrm{i}k}$ is the phase factor and $k$ is the wavevector. This model lacks both chiral and crystalline symmetries, departing from most conventional topological systems. Recent theoretical work[46] has revealed that such asymmetric models can still host topologically robust edge states—a long-overlooked possibility. Unlike the SSH model, which hosts only zero-energy paired edge states, our asymmetric model exhibits a richer phase diagram, including a phase with a single nonzero-energy edge state localized strictly at one end. In contrast to symmetry-protected systems, our asymmetric model features gap-closing-free topological transitions. To concisely illustrate these novel phenomena, we choose $v_{12} = -v_{11} = 0.2u^2$, $v_{22} = u$, and $v_{21} = -1$ for this model.

Figure 2b presents the two-dimensional (2D) phase diagram of the GWN $W_G$ versus $s_0$ and $u$. Here $W_G = W_G^{(1)} + W_G^{(2)}$, with

$$W_G^{(i)} = \left( \sum_j \oint_{\mathcal{C}_{\text{BZ}}^{(i)}} \frac{d}{dz} \arg\left[ M\left(z, E^{(i)}\right) - M_{\text{deg},j} \right] \frac{dz}{2\pi} \right) \bmod 2, \tag{2}$$

where $M\left(z, E^{(i)}\right)$ (with $i$ the band index) is the ratio of the two components of the eigenvector $\psi = (a, b)^T$, i.e., $M = a/b$. The integration contour $\mathcal{C}_{\text{BZ}}^{(i)}$ is taken as the Brillouin zone (BZ) $|z| = 1$. $M_{\text{deg},j}$ denotes the bulk eigenvector degeneracy point[46], defined as follows. For a given energy $E$, the equation $\det[H(z) - E(z)\mathbb{I}] = 0$ generally yields four solutions $z_i$, ordered by magnitude: $|z_1| \leq |z_2| \leq |z_3| \leq |z_4|$. Substituting each $z_i$ into the right eigenvalue equation $H(z)\psi(z) = E(z)\psi(z)$ gives four corresponding $M_i$. A bulk eigenvector degeneracy occurs when $M_i = M_j \equiv M_{\text{deg}}$ but $z_i \neq z_j$. According to Ref.[46], $M_{\text{deg}}$ is determined by solving the quadratic equation $\Delta = v_{11}(v_{12} - v_{21})M_{\text{deg}}^2 + (v_{12}^2 - v_{21}^2)M_{\text{deg}} + v_{22}(v_{12} - v_{21}) = 0$, yielding two $M_{\text{deg}}$ points in our model. The GWN $W_G$ essentially counts the number of $M(\mathcal{C}_{\text{BZ}})$ loops [traced by $M(z, E)$ as $z$ traverses the BZ] that enclose exactly one $M_{\text{deg}}$ point. As an integer-valued topological invariant, $W_G$ (taking values of 0, 1, or 2) directly dictates the number of TESs. Figure 2b highlights a closed path $\text{A} \rightarrow \text{B} \rightarrow \text{C} \rightarrow \text{D} \rightarrow \text{E} \rightarrow \text{F} \rightarrow \text{A}$ traversing the three phases ($W_G = 0, 1, 2$), with A and F marking the trivial and topological SSH phases, respectively. Although the conventional Berry–Zak phase $W_C$ successfully describes the SSH model[46,52], it fails to capture the topology of our asymmetric system. This is readily apparent, as the green topological region ($W_G = 1$) is misclassified as trivial ($W_C = 0$) when the Berry–Zak phase is used (see inset).

Figure 2c presents the energy spectra under open boundary conditions (OBC) along the specified closed path, color-coded by the eigenstate center of mass[53] $x_c$ (see Supplementary Fig. S1). Along the path $\text{A} \rightarrow \text{B}$ with $W_G = 0$, no edge states appear. At critical point B, the first topological phase transition occurs and $W_G$ changes from 0 to 1, generating a right-localized nonzero-energy edge state (TES 1) that persists along the path from B to D. At critical point D, a second transition occurs as $W_G$ jumps from 1 to 2, giving rise to a left-localized edge state (TES 2). This demonstrates that the two phase transitions at B and D occur without bulk gap closing. Along the return path $\text{F} \rightarrow \text{A}$, the system reverts to the SSH model, and both $W_G$ and $W_C$ shift abruptly from 2 to 0. This underscores that $W_G$ is a more general invariant, which naturally reduces to the conventional Berry–Zak phase $W_C$ under chiral symmetry.

Here, we use the Riemann sphere representation to geometrically interpret the GWN $W_G$. As illustrated in Fig. 2d, each point $M_j$ in the complex plane is stereographically projected to a corresponding point $\mathcal{M}_j$ on the Riemann sphere. Similarly, projecting both $M_{\text{deg}}$ points and $M(\mathcal{C}_{\text{BZ}})$ loops onto the Riemann sphere yields the $\mathcal{M}_{\text{deg}}$ points and the $\mathcal{M}(\mathcal{C}_{\text{BZ}})$ loops (see Fig. 2e). In system A (the trivial SSH phase), neither of the $\mathcal{M}(\mathcal{C}_{\text{BZ}})$ loops encloses the $\mathcal{M}_{\text{deg}}$ points located at the north and south poles, thereby yielding $W_G = 0$. In system B, $\mathcal{M}_{\text{deg},1}$ approaches and touches the $\mathcal{M}(\mathcal{C}_{\text{BZ}}^{(1)})$ loop—a clear signature of the critical phase transition point. In system $\mathrm{C}$, $\mathcal{M}_{\mathrm{deg},1}$ enters the $\mathcal{M}(\mathcal{C}_{\mathrm{BZ}}^{(1)})$ loop, signaling $W_G = 1$. Likewise, in system $\mathrm{D}$, $\mathcal{M}_{\mathrm{deg},2}$ intersects the $\mathcal{M}(\mathcal{C}_{\mathrm{BZ}}^{(2)})$ loop, marking the transition $W_G = 1 \rightarrow 2$. Once $\mathcal{M}_{\mathrm{deg},2}$ moves inside this loop, system $\mathrm{E}$ reaches the $W_G = 2$ phase. Finally, in system $\mathrm{F}$ (the topological SSH phase), both $\mathcal{M}(\mathcal{C}_{\mathrm{BZ}})$ loops enclose the $\mathcal{M}_{\mathrm{deg}}$ points which have returned to the poles, again giving $W_G = 2$. For each system, Fig. 2e also provides the Berry–Zak phase $W_C$, derived from the winding of the $\mathcal{M}(\mathcal{C}_{\mathrm{BZ}})$ loops around the two poles[46]. However, this conventional invariant $W_C$ is insufficient to capture the topology of the asymmetric system. We next elucidate the topological criterion for edge-state localization. For an $\mathcal{M}_{\mathrm{deg}}$ point enclosed by an $\mathcal{M}(\mathcal{C}_{\mathrm{BZ}})$ loop, the generated TES has its localization direction determined by the indices $i$ and $j$ in the pairing condition $\mathcal{M}_{\mathrm{deg}} \equiv \mathcal{M}_i = \mathcal{M}_j$46. Specifically, system $\mathrm{C}$ hosts a right-localized TES 1 due to $\mathcal{M}_{\mathrm{deg},1}$ from $\mathcal{M}_3 = \mathcal{M}_4$, whereas system $\mathrm{E}$ hosts a left-localized TES 2 due to $\mathcal{M}_{\mathrm{deg},2}$ from $\mathcal{M}_1 = \mathcal{M}_2$. See Supplementary Fig. S2 for further theoretical details.

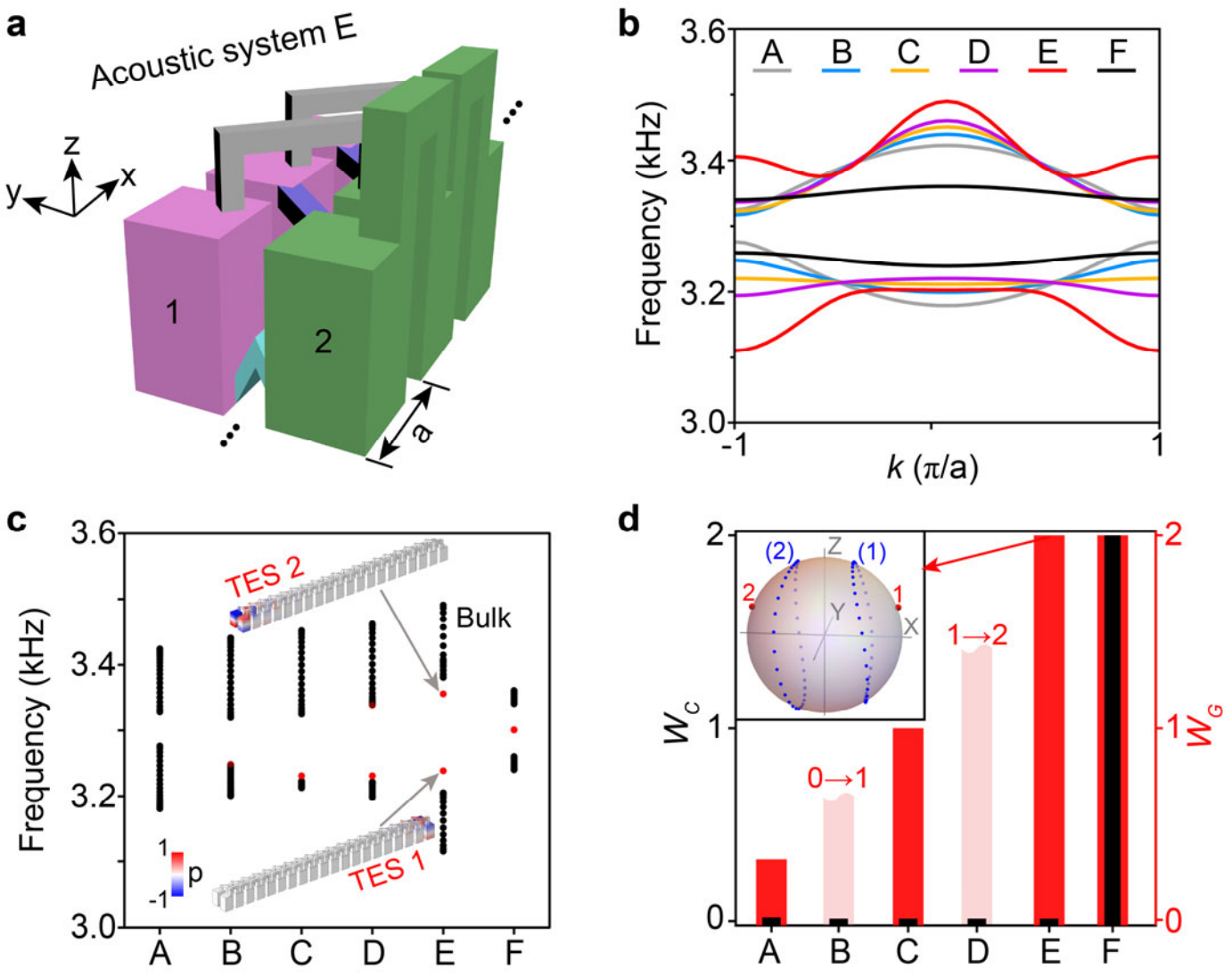

**Fig. 3 | Realization of the asymmetric acoustic lattice.** **a** Schematic of the acoustic model, shown for system $\mathrm{E}$. **b** Acoustic bulk dispersions for the six systems $\mathrm{A} - \mathrm{F}$. **c** Acoustic OBC spectra, where black (red) circles denote bulk (edge) states. Inset: pressure field distributions of TES 1 and TES 2. **d** Numerically calculated invariants $W_C$ (black, left axis) and $W_G$ (red, right axis). Inset: Riemann sphere patterns for system $\mathrm{E}$.

## Acoustic design and realization

We now implement these novel topological phenomena on an acoustic platform. By mimicking atoms with resonant cavities and couplings with narrow tubes, we translate the TB model of Fig. 2a into its acoustic counterpart. Specifically, the acoustic coupling strength is controlled by tuning the cross-sectional area of the narrow tubes, while the sign of the coupling is determined by the connection configuration[54,55]. Following this design strategy, we construct acoustic systems $\mathrm{A} - \mathrm{F}$ that correspond exactly to the six phase points of the TB model, with all acoustic couplings uniformly scaled up by a factor of $50$ (see Supplementary Fig. S3). Figure 3a illustrates the geometry of the asymmetric acoustic system $\mathrm{E}$ with a lattice constant of $a = 41.2\ \mathrm{mm}$, where the $P_z$ mode ($f_z = 3.3\ \mathrm{kHz}$) of the square resonators serves as the onsite resonance. Figure 3b presents the bulk band structures of the six acoustic systems, all of which exhibit a full band gap. Crucially, the bulk gap remains open even at the critical systems B and D, marking a stark departure from conventional symmetry-protected topological phase transitions.

Figure 3c presents the acoustic OBC spectra calculated for a strip of 20 unit cells along the $x$ direction, which further demonstrate that the topological phase transitions at B and D are gap-closing-free. The acoustic field distributions (inset) of the edge states show that TES 1 and TES 2 are indeed localized at the right and left ends, respectively. Using the acoustic pressure at each unit cell, we numerically evaluate the GWN $W_G$, together with the conventional Berry–Zak phase $W_C$ for comparison (Fig. 3d; see Supplementary Fig. S4 for details). As an example, the $\mathcal{M}$-Riemann sphere pattern for acoustic system E shows that the two $\mathcal{M}(\mathcal{C}_{\mathrm{BZ}})$ loops each enclose one $\mathcal{M}_{\mathrm{deg}}$ point, but neither winds around the polar axis, giving $(W_C, W_G) = (0, 2)$. These simulated results faithfully reproduce the theoretical predictions in Fig. 2, confirming the reliability of our acoustic design.

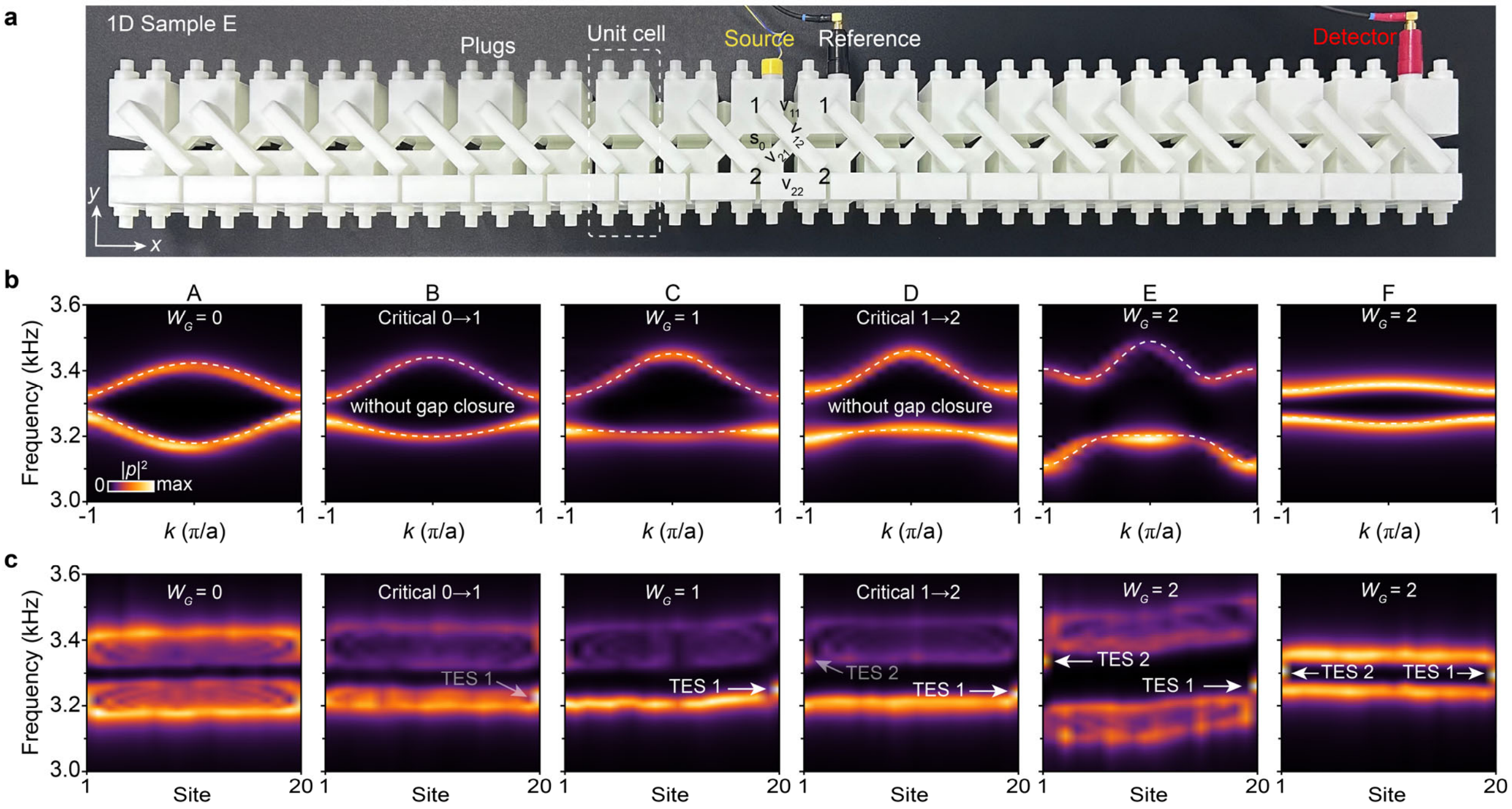

**Fig. 4 | Experimental demonstration of bulk bands and edge states.** **a** Photograph of the acoustic sample E and the experimental setup. **b** Measured bulk band dispersions (colormaps) for all six systems, compared with numerical simulations (dashed lines). The absence of gap-closure is experimentally validated at critical points B and D. **c** Site-resolved local responses, where the observed number of edge states agrees with $W_G$ for each system.

## Observation of bulk dispersions and edge states

We first experimentally measure the bulk dispersions and edge states for all six 3D-printed acoustic samples. Figure 4a shows a photograph of sample E, consisting of 20 unit cells and 40 resonant cavities with overall dimensions of approximately $815 \times 74 \times 89\ \mathrm{mm}^3$ (along the $x$, $y$, and $z$ axes, respectively). To facilitate sound excitation and signal detection, two small holes were drilled in the side wall of each resonator and sealed with threaded plugs when the holes were not in use. To excite the bulk bands, a point-like swept-frequency source was positioned in cavity $\beta$ ($\beta = 1,2$) of the $10$th unit cell (near the sample center), with a fixed probe placed nearby as a phase reference. A detector was inserted into cavity $\alpha$ ($\alpha = 1,2$) and scanned from left to right to record the acoustic pressure $\chi_{\alpha,\beta}(r)$. After performing fast Fourier transforms on all four data sets and superimposing the momentum-space responses $\mathrm{X}_{\alpha,\beta}(k)$, we obtain the bulk dispersions shown in Fig. 4b (see Supplementary Fig. S5). Remarkably, the measured bulk dispersions for systems $\mathrm{B}$ and $\mathrm{D}$ exhibit gap-closing-free topological phase transitions ($W_G = 0 \rightarrow 1$ and $1 \rightarrow 2$), which contrast sharply with symmetry-protected topological phases. Specifically, these transitions occur when a bulk eigenvector degeneracy point $\mathcal{M}_{\mathrm{deg}}$ touches the $\mathcal{M}(\mathcal{C}_{\mathrm{BZ}})$ loop on the Riemann sphere.

Next, we perform site-resolved local response measurements to identify the TESs. Specifically, with both the source and detector inserted together into cavity 1, we record the local response by scanning them cell by cell through all unit cells. Repeating this process for cavity 2 and superimposing the two data sets yield the complete spatial response shown in Fig. 4c (see Supplementary Fig. S6). System $\mathrm{A}$ (trivial SSH phase) exhibits no edge state near the $3.3\ \mathrm{kHz}$ resonance frequency. In critical system $\mathrm{B}$ ($W_G = 0 \rightarrow 1$), TES 1 begins to emerge from the lower bulk continuum into the gap. This right-localized edge state becomes clearly resolved in system $\mathrm{C}$, consistent with the GWN $W_G = 1$ and the direction criterion $\mathcal{M}_{\mathrm{deg},1} \equiv \mathcal{M}_3 = \mathcal{M}_4$. In critical system $\mathrm{D}$ ($W_G = 1 \rightarrow 2$), TES 2 begins to emerge from the upper bulk continuum. In system $\mathrm{E}$, left-localized TES 2 is clearly resolved alongside TES 1, in full agreement with $W_G = 2$ and $\mathcal{M}_{\mathrm{deg},2} \equiv \mathcal{M}_1 = \mathcal{M}_2$. Finally, system $\mathrm{F}$ (the topological SSH phase) exhibits two degenerate edge states—right-localized TES 1 and left-localized TES 2—as expected.

## Experimental visualization of the GWN

Finally, we experimentally determine the key topological invariant $W_G$, which can be directly visualized from the measured $\mathcal{M}_{\mathrm{deg}}$ points and $\mathcal{M}(\mathcal{C}_{\mathrm{BZ}})$ loops. For each system, we fabricate multiple dual-cavity samples to extract all acoustic couplings $v_{ij}$ (see Supplementary Fig. S7). From these couplings, we obtain the two $\mathcal{M}_{\mathrm{deg}}$ points by solving the equation $\Delta = 0$ and then map them onto the Riemann sphere via stereographic projection. The procedure for measuring $\mathcal{M}(\mathcal{C}_{\mathrm{BZ}})$ loops is summarized as follows. Based on the momentum-space acoustic pressure responses $\mathrm{X}_{\alpha,\beta}(k,f)$ in Fig. 4b, we extract the components $\mathrm{X}_{\alpha,\beta}(k,f_{i,k})$ ($i = 1,2$) at the eigenfrequencies $f_{i,k}$ and perform singular value decomposition (SVD) to retrieve the acoustic wave functions $\psi_i(k)$. The eigenvector ratio $M_i(k) = \psi_{i,1}/\psi_{i,2}$ is then mapped onto the Riemann sphere, and sweeping $k$ across the BZ yields the $\mathcal{M}(\mathcal{C}_{\mathrm{BZ}})$ loops (see Supplementary Fig. S8).

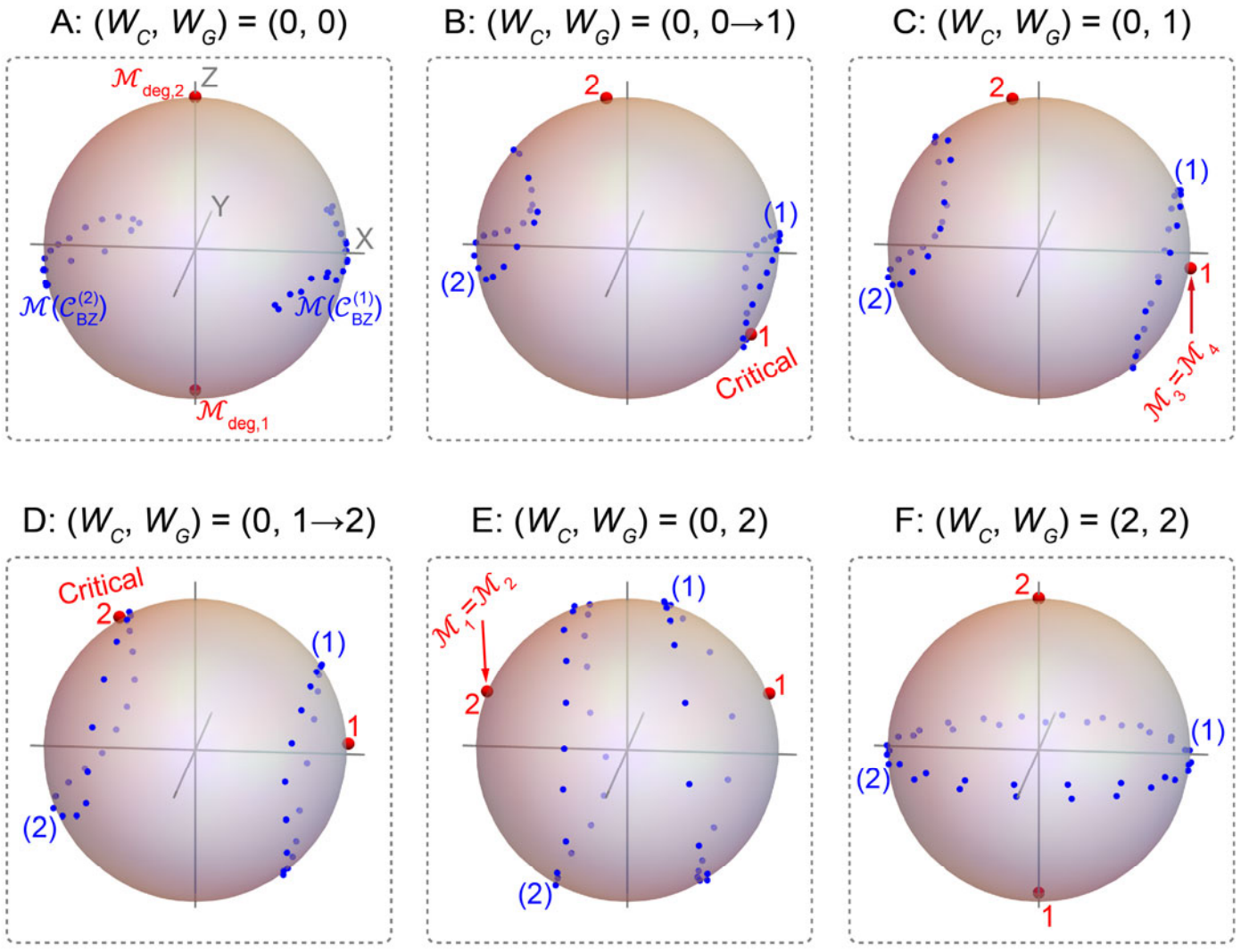

**Fig. 5 | Measured $\mathcal{M}_{\text{deg}}$ points and $\mathcal{M}(\mathcal{C}_{\text{BZ}})$ loops on the Riemann sphere.** Their enclosure relations directly encode the GWN $W_G$ and the conventional Berry–Zak phase $W_C$ (labeled above each panel). Moreover, the pairing conditions $\mathcal{M}_{\text{deg},1} \equiv \mathcal{M}_3 = \mathcal{M}_4$ and $\mathcal{M}_{\text{deg},2} \equiv \mathcal{M}_1 = \mathcal{M}_2$ identified in systems C and E confirm the localization directions of the associated TESs.

Figure 5 presents the experimentally measured $\mathcal{M}_{\text{deg}}$ points and $\mathcal{M}(\mathcal{C}_{\text{BZ}})$ loops on the Riemann sphere for the six acoustic systems $\text{A} - \text{F}$, which reproduce the theoretical predictions in Fig. 2e. Each $\mathcal{M}(\mathcal{C}_{\text{BZ}})$ loop consists of 20 discrete data points, corresponding to the number of unit cells in each acoustic sample. System A exhibits $W_G = 0$, where neither of the $\mathcal{M}_{\text{deg}}$ points (both located at the poles) is enclosed by the $\mathcal{M}(\mathcal{C}_{\text{BZ}})$ loops. Systems B and D are experimentally demonstrated to lie at the phase-transition critical points $W_G = 0 \rightarrow 1$ and $1 \rightarrow 2$, where one $\mathcal{M}_{\text{deg}}$ point touches one of the $\mathcal{M}(\mathcal{C}_{\text{BZ}})$ loops, while the other lies outside (for B) and inside (for D) the other loop. Systems C and E display $W_G = 1$ and $2$, respectively, with the corresponding $\mathcal{M}_{\text{deg}}$ points fully enclosed by the $\mathcal{M}(\mathcal{C}_{\text{BZ}})$ loops. In system F, the loops wind around $\mathcal{M}_{\text{deg}}$ points located at the poles, giving $W_G = 2$. We note that the Berry–Zak phase $W_C$ can also be determined from these measurements (see Fig. 5) via the winding of $\mathcal{M}(\mathcal{C}_{\text{BZ}})$ loops around the two poles of the Riemann sphere. For systems $\text{A} - \text{E}$, $W_C = 0$ as no $\mathcal{M}(\mathcal{C}_{\text{BZ}})$ loops encircle the poles; by contrast, $W_C = 2$ for system F owing to the loops enclosing both poles. Moreover, by inserting the experimentally extracted couplings $s_0$ and $v_{ij}$ into the bulk Hamiltonian $H(z)$, we derive the pairing conditions $\mathcal{M}_{\text{deg}} \equiv \mathcal{M}_i = \mathcal{M}_j$ that govern the localization direction of edge states (see Supplementary Fig. S8). For instance, in systems C and E, the $\mathcal{M}_{\text{deg},1} \equiv \mathcal{M}_3 = \mathcal{M}_4$ and $\mathcal{M}_{\text{deg},2} \equiv \mathcal{M}_1 = \mathcal{M}_2$ correctly dictate the right-localized TES 1 and the left-localized TES 2 at the bulk topological level, respectively.

## Discussion

We have experimentally demonstrated the GWN topological phases and gap-closing-free topological transitions by measuring the bulk bands and edge states in 1D asymmetric acoustic lattices. Through wavefunction measurements, we tracked the geometric evolution of bulk eigenvector degeneracy points $\mathcal{M}_{\text{deg}}$ and eigenvector-ratio loops $\mathcal{M}(\mathcal{C}_{\text{BZ}})$ on the Riemann sphere, thereby directly decoding the GWN $W_G$ that equals the total number of TESs. The pairing conditions $\mathcal{M}_{\text{deg}} \equiv \mathcal{M}_i = \mathcal{M}_j$ obtained from our acoustic samples verify the edge-state localization direction at the bulk topological level, in excellent agreement with the observed TESs. All experimental findings align well with numerical simulations from coupled-mode theory (see Supplementary Fig. S9).

Interestingly, the GWN framework can be readily adapted to non-Hermitian counterparts by modifying $W_G$ to incorporate contributions from $M$-plane branch points. It can be further generalized to models with long-range couplings, where the topological criterion remains structurally analogous[46]. An intriguing open question is how many topological interface states emerge when distinct GWN phases are arranged into domain-wall configurations, and whether their presence depends on the stacking order of adjacent domains. Furthermore, the 1D framework can be extended to 2D systems, where the additional momentum dimension yields diverse topological transitions (see Supplementary Figs. S10 and S11). Our work on gap-closing-free topological transitions—avoiding the transient metallic state—provides a robust platform for designing topological switches and routers immune to disorder.

# Methods

## Theoretical analysis and numerical simulation

In Fig. 2c, we evaluate the energy spectra along the path $\text{A} - \text{F}$ using a finite 1D system comprising 50 unit cells along the $x$ direction. In Fig. 2e, we uniformly sample the first BZ with 100 $k$-intervals, yielding 101 discrete data points for each individual blue loop. All simulation results in Fig. 3 are obtained using the acoustics module within the commercial COMSOL Multiphysics solver package, where the speed of sound and the density of air are set to $c = 343 \text{ m/s}$ and $\rho = 1.29 \text{ kg/m}^3$, respectively. Rather than the first mode ($\text{S}$ mode) of an isolated cavity, we select its second mode (the $P_z$ mode) as the frequency of interest for the acoustic unit cell, with a resonance frequency given by $f_z = 0.5c/h$ (where $h$ is the cavity height). For the finite system in Fig. 3c, the supercell consists of 20 unit cells. At its OBC boundaries, only fully intact cavities are retained, while partially connected coupling tubes are omitted.

## Experimental measurement

All acoustic samples were fabricated via 3D printing using epoxy resin with a thickness of 2 mm, which serves as a perfect rigid boundary condition. To facilitate sound excitation and signal detection, circular holes with a radius of 9 mm were drilled into each cavity, along with correspondingly sized plugs. In the measurements, an acoustic source (frequency swept from 2.9 kHz to 3.7 kHz with a 1 Hz step), driven by the output generator module of an audio analyzer (B&K 3560C), was inserted into the sample. The acoustic signals were recorded using a probe (B&K 4958), while an identical probe was fixed nearby to serve as a phase reference. The momentum-space spectra in Fig. 4b are acquired by taking a 1D Fourier transform of the real-space signals measured with the source fixed at the sample center. Extracting the eigenfrequency data at each $k$ and applying SVD yields the momentum-space wavefunctions and eigenvector-ratio loops in Fig. 5.

For Fig. 4c, we place the source and detector in the same cavity and scan through all unit cells to directly map the site-resolved local responses, thereby identifying the edge states.

## Data availability

All the data supporting this study are displayed in the main text and Supplementary Information. Additional data related to this study are available from the corresponding authors upon request.

## Author contributions

H.Q. and C.Q. conceived the idea and supervised the project. H.Q. carried out the theoretical analysis and did the simulations and experiments. H.Q. and C.Q. analyzed the data and wrote the manuscript.

## Funding

This work is supported by the National Natural Science Foundation of China (Grants No. 12404510 and No. 12374418), the National Key R&D Program of China (Grant No. 2023YFA1406900), the Natural Science Foundation of Jiangxi Province (Grant No. 20262BAC200548), and the Ganpo Talent Program of Jiangxi Province (Grant No. gpcj20260050).

## Competing interests

The authors declare no competing interests.

**Correspondence** and requests for materials should be addressed to Huahui Qiu or Chunyin Qiu.